\documentclass[conference]{IEEEtran}
\usepackage{cite}
\usepackage{amsmath}
\usepackage{graphicx}
\usepackage{caption}
\usepackage[a4paper, total={184mm,239mm}]{geometry}
\usepackage{booktabs}
\usepackage{tabularx}
\usepackage{xspace}

\newcommand{\design}{PanAgretti\xspace}
\newcommand{\listout}[1]{\noindent\textbf{#1}}

\begin{document}

\title{PanAgretti: A Panel-Scale Computing Substrate for Agentic AI Serving}

\author{
\IEEEauthorblockN{
Tianqi Zhang\IEEEauthorrefmark{1},
Jason Kong\IEEEauthorrefmark{1},
Ryan Baum\IEEEauthorrefmark{2},
Benjamin Scott\IEEEauthorrefmark{1},
Yuyang Wang\IEEEauthorrefmark{3},
Yue Pan\IEEEauthorrefmark{1},\\
Junda Chen\IEEEauthorrefmark{1},
Chien-Yi Yang\IEEEauthorrefmark{1},
Mingu Kang\IEEEauthorrefmark{1},
Alex Meng\IEEEauthorrefmark{2},
Keren Bergman\IEEEauthorrefmark{2},
Tajana Rosing\IEEEauthorrefmark{1}
}
\IEEEauthorblockA{
\IEEEauthorrefmark{1}University of California, San Diego \quad
\IEEEauthorrefmark{2}Columbia University \quad
\IEEEauthorrefmark{3}University of Connecticut
}
\IEEEauthorblockA{
\{tiz014, jckong, bmscott, yup014, juc049, chy036,
m7kang, tajana\}@ucsd.edu\\
rb3887@columbia.edu,
\{meng, bergman\}@ee.columbia.edu,
yuyang.wang@uconn.edu
}
}

\maketitle

\begin{abstract}
Agentic large language model (LLM) serving requires growing capacity for model weights and persistent session state while maintaining low response latency. Meeting these demands requires both a larger integration footprint and efficient communication across it. We propose \design, a heterogeneous architecture that integrates compute and memory resources on a $600~\mathrm{mm} \times 600~\mathrm{mm}$ glass panel, with specialized nodes for prefill and decoding. We co-design a switch-free all-to-all optical datalink and route-aware power provisioning to deliver low latency and high bandwidth while calibrating launch power per route to reduce laser source power. Panel-optimized session recovery and dynamic session rebalancing accelerate KV-cache transfers and manage changing loads. \design achieves up to $7.7\times$ decoding speedup over an NVLink-based system and $2.3\times$ over a wafer-scale silicon-interposer system.
\end{abstract}

\section{Introduction}

Large language models (LLMs) are increasingly deployed as agents for tasks ranging from autonomous software engineering~\cite{Yang1} to dynamic web navigation~\cite{Zhou}, through sequences of model invocations and external tool executions. Dependencies between these steps make response delays accumulate along the program's critical path~\cite{Luo}. Serving these agents requires executing large mixture-of-experts (MoE) models, including trillion-parameter designs~\cite{Xu1,Yang2,KimiTeam}, while maintaining persistent session state across interactions~\cite{Luo}. A trillion-parameter model alone requires approximately 2~TB of weights, while long contexts can require tens of gigabytes of key--value (KV) cache per session~\cite{Yang2}. Persistent KV state enables reuse across turns, while growing histories and concurrency increase the required memory capacity and processing bandwidth~\cite{Li1,Wu}.

Disaggregated serving separates compute-intensive prefill from memory-intensive decode, enabling independent resource allocation and hardware specialization~\cite{Zhong,Patel,Qin}. xPUs with powerful computing units suit prefill, while near-memory processing (NMP) exploits stacked-DRAM bandwidth for decoding~\cite{Pan,Li3,Li2}. However, transferring KV state between pools or restoring it after tool calls can extend time to first token (TTFT), while distributed MoE decoding repeatedly dispatches activations to experts and combines their outputs~\cite{Li1,Goldman}. In our evaluated NMP--NVLink system, these all-to-all exchanges account for up to 84\% of decoding latency. Scaling such systems therefore requires expanding integrated compute and memory capacity while preserving bandwidth for bulk KV transfers and low latency for repeated expert exchanges.

\begin{figure}
    \centering
    \includegraphics[width=\linewidth]{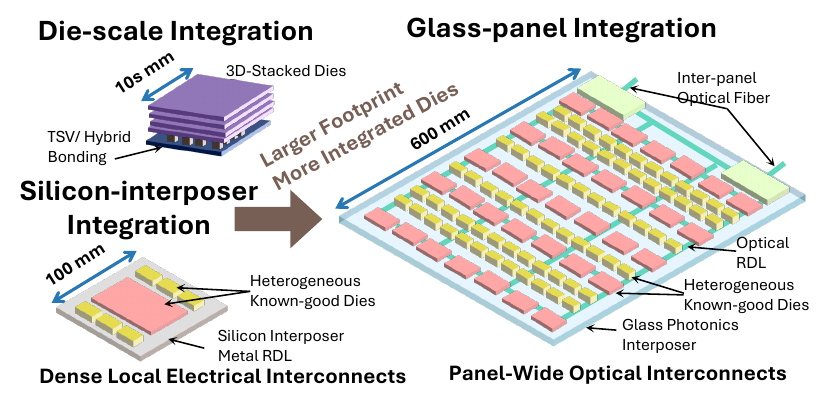}
    \caption{Physical scales of heterogeneous integration. Die stacking and silicon interposers provide dense local compute--memory connectivity, while glass panels offer a larger carrier for heterogeneous assemblies and an opportunity for panel-wide optical interconnection.}
    \vspace{-12pt}
    \label{fig:intro_panel}
\end{figure}

Advanced packaging increases integrated compute and memory density through die stacking and silicon interposers, as illustrated in Figure~\ref{fig:intro_panel}. Silicon interposers provide dense electrical wiring among separately fabricated logic dies and memory stacks, allowing heterogeneous assemblies. However, lateral integration remains bounded: a reticle-sized die occupies approximately 800~mm$^2$, while wafer-scale silicon is constrained by the wafer diameter, typically 300~mm~\cite{Iff,Chun}. Hybrid bonding increases vertical compute--memory density but does not enlarge the lateral placement area available for additional dies and communication interfaces~\cite{Cao}.

Expanding the footprint also requires effective communication across it. In a representative wafer-on-wafer hybrid-bonded architecture, electrical links connect overlapping reticles on opposite wafers, so physical placement determines direct connectivity~\cite{Iff}. Communication between nonadjacent regions traverses intermediate links and routers, where all-to-all traffic competes for shared resources~\cite{Iff,Tang}. High local bandwidth therefore does not guarantee high wafer-wide all-to-all throughput. For agentic serving, scaling compute and memory must be matched by a fabric supporting frequent expert exchanges and bulk KV transfers across the footprint.

Glass-panel packaging and photonic interconnects provide complementary capabilities for addressing these requirements. Glass processing supports through-glass vias and panel formats reaching $600\times600$~mm~\cite{Braun}, approximately $5.1\times$ the geometric area of a 300-mm wafer. This larger carrier provides space for separately fabricated xPUs, NMP logic, stacked memory, and photonic interfaces. Dense local electrical connections can supply compute--memory bandwidth within each node, while low-loss silicon nitride (SiN) waveguides carry traffic across the panel. Electronic--photonic conversion and dense wavelength-division multiplexing (DWDM) enable multiple high-speed channels to share each waveguide~\cite{Wang1,Geravand,Wang2}. Together, these capabilities support heterogeneous resource integration beyond a silicon-wafer footprint and deliver high bandwidth and low-response-latency communication across that larger area.

We propose \design~\footnote{\design combines panel-scale agentic serving with a nod to agretti, a plant historically used to produce soda ash for glassmaking.}, a panel-scale heterogeneous architecture for agentic serving. A small pool of xPU--HBM nodes handles prefill, while a larger pool of NMP nodes accesses locally stacked monolithic-3D (M3D) DRAM for decoding. Fixed passive optical paths provide direct all-to-all connectivity without intermediate fabric switches, and the logic-die interface supports concurrent transfers to different peers. Route-aware power provisioning matches launch power to each fixed path's optical loss, reducing laser power relative to provisioning every connection for the worst case. The serving mechanisms exploit this connectivity for repeated agentic turns. Auxiliary-assisted session recovery stripes KV transfers across the direct link and available paths through auxiliary nodes, aggregating otherwise idle link bandwidth. Dynamic rebalancing adjusts resident-session placement as tool calls, session resumptions, and context growth change active loads. These mechanisms use the panel fabric to accelerate session recovery and reduce imbalance during decoding.

This paper makes the following contributions:
\begin{itemize}
\item We propose a glass-panel architecture that integrates compute-intensive prefill and memory-intensive decode resources beyond silicon-wafer footprint for agentic serving.
\item We design a passive optical all-to-all network and electronic interface for low-latency communication, with path-aware optical power provisioning to reduce laser power.
\item We develop mechanisms for fast session recovery and dynamic load balancing, using distributed links to accelerate KV transfers and reduce decode-node imbalance.
\item Our design achieves up to $7.7\times$ decoding speedup over the same processors connected by NVLink and $2.3\times$ over a wafer-scale silicon-interposer system.
\end{itemize}

\section{Background and Related Work}

\subsection{Agentic Serving}

Agentic serving alternates dependent LLM invocations with tool execution, so both TTFT after session resumption and TPOT contribute to task completion time~\cite{Li1,Luo}. Disaggregated serving separates prefill and decode, allowing independent resource allocation, batching, and tensor/data/expert parallelism~\cite{Zhong,Goldman}. Compute-oriented accelerators suit prefill, while NMP accelerates memory-intensive decoding, including attention over resident KV state~\cite{Pan,Li3,Li2}. Connecting these resources introduces two communication requirements.

\listout{Low-Latency All-to-All.}
Expert parallelism (EP) distributes MoE experts across nodes, requiring token dispatch and output combination at every MoE layer~\cite{Goldman}. For decoding, the small per-peer messages mean startup overhead $\alpha$ can dominate the transfer cost $T\approx\alpha+S/\beta$, where $S$ is payload size and $\beta$ is effective bandwidth. Communication kernels reduce software overhead, but interface latency, switch traversal, and shared-link contention still affect exchanges~\cite{Goldman}. Their repetition throughout decoding makes low-latency concurrent communication important for TPOT.

\listout{KV Transfers Across Agentic Turns.}
Repeated tool calls can trigger KV transfers among prefill, decode, and KV pools as sessions pause and resume~\cite{Li1,Qin}. Long contexts can require tens of gigabytes of KV state, while each turn decodes few tokens~\cite{Zhu1}. Substantial state movement is thus amortized over few decoded tokens. For bulk transfers, $S/\beta$ dominates, making bandwidth important for limiting TTFT, particularly when multiple sessions resume concurrently.

\subsection{Glass Panel and Photonic Datalink }

Glass panels provide a large carrier for heterogeneous compute dies, memory stacks, and photonic interfaces (Figure~\ref{fig:intro_panel}). Like silicon interposers, they support assemblies of independently fabricated known-good dies, accommodating different fabrication processes for compute, memory, and photonics. While silicon interposers and wafer-scale silicon primarily use electrical interconnects, glass-photonic interposers combine local electrical connectivity with optical links between dies~\cite{Hsueh}.

A recent panel-scale photonic proposal uses thermally controlled crossbar switches to establish routes through shared optical channels~\cite{Hsueh}. Its PIC-embedded variant connects photonic chiplets through fiber arrays embedded in the glass carrier, rather than waveguides patterned directly on glass. Overlapping routes must be time-multiplexed, limiting concurrent communication. Its active switches also introduce area overhead, heater power consumption, and cumulative optical loss. Thermal tuning further adds reconfiguration delay when routes change~\cite{Sun}. These costs motivate us to explore passive optical connectivity for concurrent, latency-sensitive communication.

Recent fabrication advances provide an opportunity for optical routing directly on glass. Silicon nitride (SiN) waveguides are attractive for high-density optical redistribution on glass~\cite{Jin}, as strong optical confinement supports small routing pitches and compact bends, while low-loss propagation and interlayer coupling demonstrated in deposited SiN platforms provide a path toward scalable multilayer routing~\cite{Sherwood-Droz}.
Complementary glass-interposer demonstrations integrate optical waveguides, through-glass vias, and electronic and photonic dies~\cite{Brusberg}. Dense wavelength-division multiplexing (DWDM) carries independent wavelength channels on each waveguide, increasing bandwidth without proportionally increasing routing width~\cite{Wang1}; silicon-photonic I/O chiplets have demonstrated Tb/s aggregate data rates~\cite{Wade}. Together, these capabilities motivate \design's integration of heterogeneous resources with passive optical paths to support frequent all-to-all exchanges and bulk KV transfers without runtime optical route reconfiguration.

\begin{figure*}[h]
    \centering
    \includegraphics[width=\linewidth]{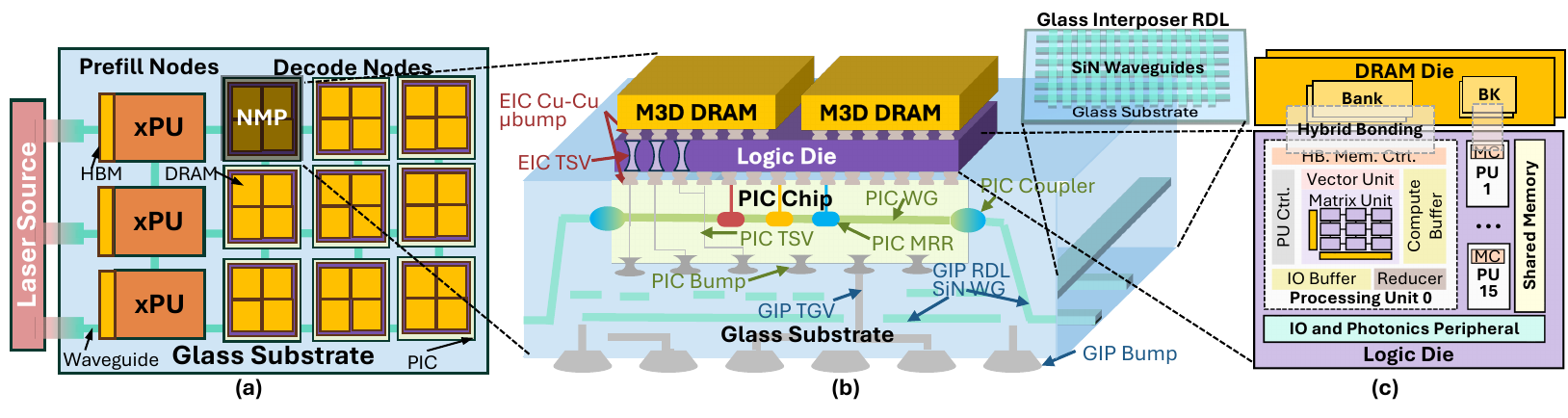}
    \vspace{-12pt}
    \caption{(a) Panel-scale organization of prefill and decode nodes. (b) Cross-sectional view of a decode node integrating M3D-DRAM, logic die, embedded PIC, and glass optical routing. (c) NMP logic die with bank-level processing and optical I/O.}
    \label{fig:arch}
    \vspace{-12pt}
\end{figure*}

\section{\design Architecture}

We describe \design from the panel down to the die, in the order of Figure~\ref{fig:arch}: the panel layout, the packaging of a single node, and the photonic interface within that node.

\design integrates compute-oriented prefill nodes and memory-oriented decode nodes on a glass interposer (GIP), as shown in Figure~\ref{fig:arch}(a). The evaluated system contains 8 prefill nodes and 56 decode nodes, on a 600$\times$600 mm panel. Prefill nodes use xPUs and local HBM for compute-intensive execution, while decode nodes use near-memory processing (NMP). Between the nodes, dedicated and fixed optical paths provide all-to-all connectivity without intermediate fabric switches.

Figure~\ref{fig:arch}(b) shows the packaging structure using a decode node as an example. To provide dense electrical connections for high-internal-bandwidth memory access in NMP, the monolithic-3D (M3D) DRAM stacks are hybrid-bonded to the logic die through dense Cu-Cu connections. The logic die integrates NMP compute and DRAM controllers for decoding, and the electronic driver portion of the optical interface.

A separately fabricated photonic integrated circuit (PIC) is embedded in a GIP cavity beneath the logic die through post-silicon assembly~\cite{Brusberg}. The cavity positions the PIC's optical ports for direct coupling between its internal waveguides (WGs) and passive SiN WGs in the GIP's optical redistribution layers (RDLs)~\cite{Hsueh,Ravichandran,Brusberg}. Cu--Cu bumps connect the PIC to the logic die, for short electrical paths between the drivers/receivers and photonic devices. Separate electronic and photonic dies allow each to use its respective fabrication process~\cite{Hsueh}.

On the PIC, microring resonator (MRR) modulators perform electrical-to-optical conversion, while MRR filters select wavelength channels for optical-to-electrical conversion by photodetectors. We implement inter-node routing in the passive SiN RDLs to extend optical paths across the panel beyond individual PIC dimensions. Power and low-speed control enter through bottom-side GIP bumps and metal-filled through-glass vias (TGVs). Electrical RDLs distribute power and control to the PIC and upper dies through their vertical electrical interfaces.

\subsection{NMP for Decoding}

Each node stacks memory, logic, and photonics vertically, keeping high-bandwidth memory access electrical and sending only inter-node traffic off the node optically. The cross-section of a decode node in Figure~\ref{fig:arch}(b) makes the resulting layering visible. Each PU streams weights and KV entries from its assigned banks, allowing computation to exploit the internal bandwidth of M3D-DRAM. This bank-local organization follows established NMP designs~\cite{Li2,Pan,Li3}.

MoE experts are distributed across decode nodes, with each expert's weights striped across banks and PUs within its assigned node. Incoming token activations enter the PU I/O buffers, and matrix units execute the FFN using locally resident weights. We introduce a PU-local reducer that accumulates partial results from the matrix units before passing them to the I/O datapath to keep intermediate partial sums within each PU and reduce I/O traffic. For attention, each session's KV cache is distributed across the banks of its current single decode node, allowing the associated PUs to process different KV partitions in parallel. The I/O and photonics peripheral connects PU I/O buffers to the panel optical fabric through the communication interface described next.

\subsection{Logic-die Communication Interface}
\label{sec:io_interface}

The logic-die interface steers traffic over the passive optical fabric for fast latency-sensitive all-to-all FFN expert exchanges and bandwidth-intensive P2P session recovery. As shown in Figure~\ref{fig:datalink}, each source-destination pair has separate transmit and receive queues backed by dedicated optical links. In all-to-all mode, the reorder fabric maps outgoing NMP data to destination-specific Tx queues and incoming data to local buffers. Independent queues decouple link service from NMP buffer accesses, allowing concurrent transfers to different peers.

A direct P2P connection cannot exploit bandwidth provisioned for other peers. \design therefore supports an \emph{auxiliary-assisted P2P mode}, which stripes a transfer across the direct link and available paths through auxiliary nodes. Each indirect path traverses one auxiliary node and two optical links. At the auxiliary node, an electrical bypass forwards received data from the Rx path into the Tx queue for the final destination. Forwarding uses only the I/O queues, bypassing NMP DRAM and compute buffers. This mode aggregates otherwise idle link bandwidth at the cost of an additional optical hop and O/E/O conversion, without optical route reconfiguration or a DRAM write-read round trip.

\subsection{Panel-Scale Photonic Datalink}

\begin{figure}
    \centering
    \includegraphics[width=\linewidth]{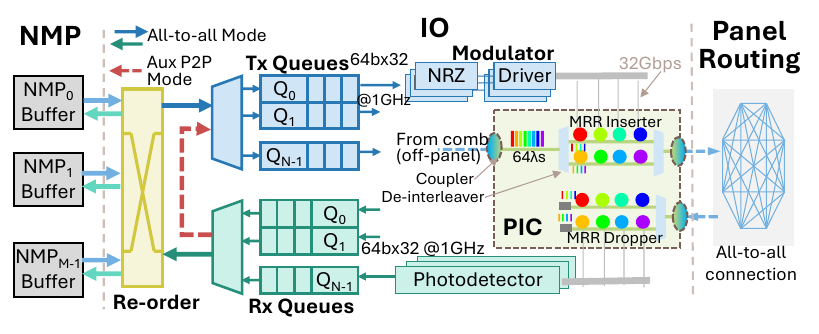}
    \vspace{-18pt}
    \caption{I/O datapath and photonic interface supporting passive panel-scale all-to-all communication and auxiliary-assisted point-to-point forwarding.
    }
    \label{fig:datalink}
    \vspace{-18pt}
\end{figure}

\listout{Photonic Interface.}
Figure~\ref{fig:datalink} shows the photonic interface connected to the logic die.
Each optical link carries 64 wavelength channels at 32~Gb/s per channel using non-return-to-zero (NRZ) modulation. To sustain this bandwidth at the logic die's 1~GHz clock, each Tx queue supplies 32 bits per wavelength per cycle, forming a $64\times32$-bit electrical datapath. These bits are serialized into 64 streams that drive the corresponding MRR modulators. An off-panel frequency-comb source supplies such 64 wavelength carriers. Two stages of even--odd de-interleaving partition these carriers into four 16-channel buses, increasing the wavelength spacing within each bus fourfold. This reduces off-resonant MRR traversals, limiting accumulated insertion loss and relaxing inter-channel crosstalk constraints~\cite{Rizzo,Wang1}. After modulation, interleavers recombine the channels, and optical couplers launch them onto the dedicated panel waveguide. At the receiving endpoint, de-interleavers and MRR drop filters separate the channels for photodetection. Receive circuitry delivers the recovered data to Rx queues for local NMP processing or auxiliary forwarding.

\listout{Passive Routing.}
The 64-node all-to-all requires $64\times63=4{,}032$ datalinks.  We use two passive SiN routing layers, assigning horizontal and vertical segments to separate layers. Each waveguide carries 64 wavelengths at 32~Gb/s per wavelength, or $64\times32~\mathrm{Gb/s}\approx2$~Tb/s per directed link. Across 63 peers, the aggregate bidirectional bandwidth per node is $126\times2\mathrm{Tb/s}=31.5~TB/s$ per node, using only 4032 directed waveguide paths across the panel. The $10~\mu$m waveguide pitch~\cite{Jin} keeps routing channels narrow relative to the 600$\times$600 mm panel, providing enough room for such connections.

\listout{Route-Aware Power Provisioning (RAPP).}
Panel-scale optical paths vary substantially in length and loss. Even with SiN propagation loss below $0.1$~dB/cm~\cite{Lu}, the highest-loss route can require up to $4\times$ the launch power of the lowest-loss route to maintain the same receiver margin. Equal splitting would therefore over-provision lower-loss connections.

\design assigns unequal splitter ratios according to their characterized losses given the fact that all routes are fixed. For a source $s$, the branch toward destination $d$ receives a fraction
$f_{sd}=10^{L_{sd}/10}/\sum_{j\neq s}10^{L_{sj}/10}$,
where $L_{sd}$ is the optical loss of that route. Thus, longer paths receive a larger share of the laser power, while shorter paths avoid worst-case provisioning. The ratios are configured once during link calibration at system bring-up. Since the physical source-destination paths do not vary with workload or scheduling decisions, no runtime optical power reconfiguration is required.

\section{Agentic Serving on \design}

Agentic serving interleaves LLM token generation with tool execution, requiring session context to persist across pauses and become available when tool results return. \design retains this context in place: each session's KV cache resides on one of the $M$ decode nodes, its \emph{owner}, which together support $M$-way DP attention decoding, while the other $N$=$xy$ prefill nodes are organized as $y$-way DP and $x$-way TP. Prefill nodes remain stateless between turns: upon tool completion, a prefill replica retrieves the historical KV from the owner, processes the appended tokens, and returns the new KV to the owner for resumed generation. Because prefill is compute-bound, it runs on the xPU pool rather than at the owner, so every turn begins and ends with a KV transfer across the panel.

This flow introduces two scheduling challenges. First, the per-turn KV reload is a point-to-point transfer on the TTFT path, and each directed pair uses a single 2Tb/s link, so a reload is bounded by that link while the owner's other 62 links may sit idle. Large contexts and bursty tool returns can therefore extend session-recovery latency. Second, sessions pause, resume, and grow independently, causing active attention loads to diverge across decode nodes. We address these challenges through auxiliary-assisted session recovery, which distributes KV transfers across direct and auxiliary paths, and decode-step rebalancing, which migrates active sessions as loads change.

\subsection{Auxiliary-Assisted Session Recover (AASR)}
We model context reload as a point-to-point transfer from one of the $M$ memory nodes to a selected prefill node group containing $x$ nodes for attention. Although the 64-endpoint fabric provides $2\times63b$ aggregate bidirectional bandwidth per endpoint, each directed pair is limited to $b$=2Tb/s bandwidth. Unused links to other endpoints cannot increase this bandwidth without forwarding. AASR uses the auxiliary forwarding interface in Section~\ref{sec:io_interface} to access additional available links.

For each selected TP group, let $d_{mp}$ denote the KV volume requested by receiving rank $p$ from memory owner $m$. The scheduler partitions this demand across the direct link and eligible auxiliary paths:
\begingroup
\setlength{\abovedisplayskip}{2pt}
\setlength{\belowdisplayskip}{2pt}
\setlength{\abovedisplayshortskip}{2pt}
\setlength{\belowdisplayshortskip}{2pt}
\begin{equation}
    \Pi_{mp} = \{(m,p)\} \cup
    \{(m,a,p) : a \in \mathcal{A}_{mp}\},
\end{equation}
\endgroup
where $\mathcal A_{mp}$ contains available forwarding nodes distinct from the endpoints. Each auxiliary path consumes capacity on both directed links and the intermediate forwarding interface; these resources must be shared across concurrent reloads.

Let $z_{mp\pi}$ be the volume assigned to path $\pi$. We minimize the bandwidth-dominated completion time $T$ of an admitted recovery batch:
\begingroup
\setlength{\abovedisplayskip}{3pt}
\setlength{\belowdisplayskip}{3pt}
\setlength{\abovedisplayshortskip}{2pt}
\setlength{\belowdisplayshortskip}{2pt}
\setlength{\jot}{1pt}
\begin{equation}
\begin{aligned}
\min_{z\ge0}\quad &T,\\
\mathrm{s.t.}\quad
&\sum_{\pi\in\Pi_{mp}}z_{mp\pi}=d_{mp},
\quad
\sum_{m,p}\sum_{\pi\in\Pi_{mp}}
A_{r\pi}z_{mp\pi}\le C_rT.
\end{aligned}
\end{equation}
\endgroup
Here, $A_{r\pi}$ specifies the per-unit-volume consumption of resource $r$ along path $\pi$, and $C_r$ is its residual bandwidth after reserving ongoing traffic, including prefill collectives. Resources cover directed links, endpoint memory/IO, and auxiliary forwarding capacity. Jointly constraining these resources prevents multiple TP ranks from independently claiming the full bandwidth of a shared memory-to-auxiliary link.

For online scheduling, we approximate this allocation by visiting pending reloads round-robin and assigning each chunk to the path with the smallest projected bottleneck service time plus fixed path delay. Each assignment updates reservations for all traversed resources. The scheduler submits the path assignments and destination offsets to the IO controller, which temporarily reconfigures the reorder network to forward data packets onto their selected NMP buffers or auxiliary paths.

\subsection{Fine-grained Decoding Migration}
\begin{figure}
    \centering
    \includegraphics[width=0.87\linewidth]{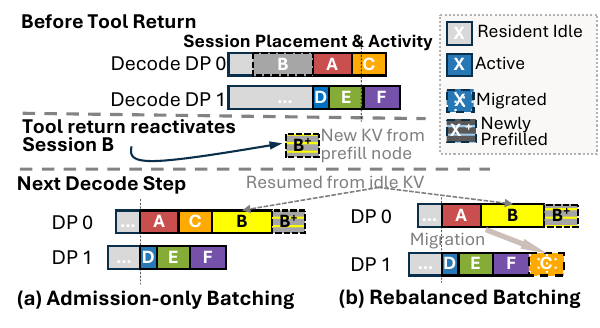}
    \vspace{-8pt}
    \caption{Admission-only versus rebalanced batching during agent-session reactivation. Rebalancing migrates active sessions after tool returns to reduce decode-node load imbalance.}
    \vspace{-18pt}
    \label{fig:sch}
\end{figure}

Agentic sessions asynchronously pause for tool calls and later resume, while their KV contexts remain at the original memory nodes. As a result, a placement that was balanced at admission~\cite{Li4,Kwon}  can become skewed as different sessions suspend, return, and grow across turns. Admission-only batching can place new sessions on underloaded nodes, but cannot correct imbalance among already resident sessions. \design therefore uses the panel high-bandwidth interconnect to reconsider active-session placement at decode-step boundaries.

Figure~\ref{fig:sch} shows this DP imbalance. Before the tool return, session B is idle and the active-context loads of the two DP nodes are relatively balanced. When B resumes at its owner, DP~0 becomes more heavily loaded. Admission-only batching preserves this placement, whereas \design moves session C to DP~1 at the next decode-step boundary to reduce the imbalance with one KV transfer.

We formulate decode-step rebalancing as a context-length-aware lexicographic repacking problem. The primary objective is to minimize the maximum active-context load across the $M$ decode DP nodes, while the secondary objective minimizes the KV state moved to reach that balance:
\begingroup
\setlength{\abovedisplayskip}{2pt}
\setlength{\belowdisplayskip}{2pt}
\setlength{\abovedisplayshortskip}{2pt}
\setlength{\belowdisplayshortskip}{2pt}
\begin{equation}
\underset{\mathbf a\in\mathcal F}{\operatorname{lex\ min}}
\left(
\max_m \sum_{s:a_s=m}\ell_s,\quad
\sum_s K_s\,\mathbf{1}[a_s\ne o_s]
\right).
\end{equation}
\endgroup
Here, $\ell_s$ denotes the current context length of active session $s$, which we use as the decode-load proxy, $K_s$ is its KV size, $o_s$ is its current DP owner, and $a_s$ is its assignment for the next step. Tool-waiting sessions remain resident but do not contribute to the active DP load.

We approximate this objective with a lightweight greedy rebalancer. At each decode-step boundary, the runtime identifies the highest- and lowest-load nodes and selects a memory-feasible session move that most reduces their load difference. Ties prefer smaller KV transfers. A move is accepted only if it strictly reduces the selected pair's load difference. Projected loads are updated after each move until the imbalance ratio is below a threshold. A migrated session resumes on its new owner after its KV transfer completes.

\section{Evaluation}
\begin{table}[t]
\centering
\caption{\design hardware configuration}
\label{tab:hw}
\vspace{-4pt}
\scriptsize
\setlength{\tabcolsep}{2pt}
\renewcommand{\arraystretch}{0.84}

\begin{tabularx}{\columnwidth}{@{}l>{\raggedright\arraybackslash}X@{}}
\toprule

\multicolumn{2}{c}{\textbf{System}} \\
\midrule
Panel
& $600~\mathrm{mm} \times 600~\mathrm{mm}$; $8 \times 8$ node topology \\
Datalink
& Passive all-to-all; 64 $\lambda$/link; 32 Gb/s/$\lambda$;
  31.5 TB/s/node \\

\midrule
\multicolumn{2}{c}{\textbf{Decode NMP}} \\
\midrule

\multicolumn{2}{c}{\textit{M3D DRAM Die}} \\
Organization
& 32 GB; 16 pCH/chip; 16 banks/pCH;
  256-bit internal I/O/bank \\

Timing~\cite{Pan}
& $t_{\rm RCD}/t_{\rm RP}/t_{\rm RAS}
  = 23/4.8/50.3$ ns; 16 TB/s internal BW \\

\multicolumn{2}{c}{\textit{Logic Die}} \\
Compute
& 1 GHz; 16 PUs; 32 matrix units/PU;
  $32\times32$ MAC/matrix unit;\\
 & 4 MB buffers/PU (2 MB compute + 2 MB I/O); 16 MB shared memory \\
I/O
& 63 TX + 63 RX links; 256 KB queue/link \\

\bottomrule
\end{tabularx}
\vspace{-12pt}
\end{table}

\begin{figure*}[t]
    \centering

    \begin{minipage}[t]{0.32\textwidth}
        \centering
        \includegraphics[width=\linewidth]  {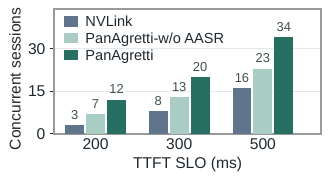}
        \captionof{figure}{Concurrent sessions meeting TTFT SLOs under bursty recovery.}
        \label{fig:ttft}
    \end{minipage}
    \hfill
    \begin{minipage}[t]{0.35\textwidth}
        \centering
        \includegraphics[width=\linewidth]{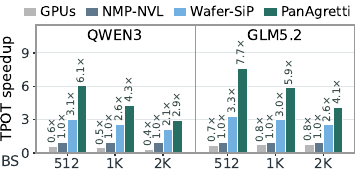}
        \captionof{figure}{TPOT speedup for Qwen3 and GLM-5.2 across decode batch sizes.}
        \label{fig:tpot}
    \end{minipage}
    \hfill
    \begin{minipage}[t]{0.29\textwidth}
        \centering
        \includegraphics[width=\linewidth]
        {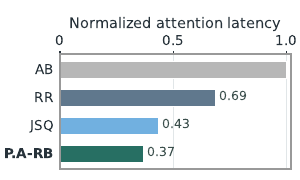}
        \captionof{figure}{Decode attention latency under different DP scheduling policies.}
        \label{fig:attn}
    \end{minipage}
    \vspace{-12pt}

\end{figure*}

\subsection{Experimental Setup}

\listout{Hardware Setup.}
Table~\ref{tab:hw} summarizes the hardware configuration. The $8\times8$ system contains 8 prefill nodes and 56 decode NMP nodes, interconnected through passive optical datalinks. Each prefill node follows a B200-like design with 2.25 PFLOP/s compute and 8 TB/s memory bandwidth. Each NMP node integrates four M3D-DRAM dies, with DRAM access energy of 0.43 pJ/bit~\cite{Pan}. The Verilog logic design is synthesized using Synopsys Design Compiler with 7-nm ASAP7~\cite{Clark}; SRAM is modeled with FinCACTI~\cite{Shafaei}.

\listout{Baselines.}
We consider three baselines. \textit{\textsf{GPU}} models a 64-GPU B200 cluster using the NVL72-style 1.8~TB/s fifth-generation NVLink interconnect. We use the same 8/56 prefill--decode allocation as \design.
\textit{\textsf{NMP-NVL}} uses the same processor design as \design but replaces the passive optical datalink with the 1.8~TB/s NVSwitch interconnect.
For \textit{\textsf{WaferSiP}}, the packaging and communication runtime follow prior wafer-on-wafer hybrid-bonded WSI~\cite{Iff}, and LLM serving adopts the optimized wafer-scale dataflow from prior work~\cite{Tang}. We instantiate the 64 nodes as an $8\times8$ 2-D mesh, where each node connects to its four neighbors. Each neighbor link provides 4~TB/s per direction, yielding $4~\mathrm{TB/s}\times2\times4=32$~TB/s aggregate bidirectional bandwidth per interior node, close to \design's 31.5~TB/s/node. NVL and WaferSiP use the same processor and memory configuration as \design.

\listout{Simulation.}
We build a profile-driven simulator, following
AIConfigurator~\cite{Xu3}, to evaluate \design and all baselines within the same execution framework. The simulator integrates LLMCompass~\cite{Zhang} for operator modeling and Ramulator~\cite{Kim} for detailed memory simulation. NVLink communication is calibrated from TensorRT-LLM kernel measurements~\cite{NVIDIA}. Across interconnects, we preserve the same workload, operator execution, and measured software/setup overhead.

\listout{Benchmark.}
We evaluate GLM5.2-744B-A40B~\cite{GLM-5-Team} and Qwen3-235B-A22B~\cite{Yang2} with FP16 decoding. Codex traces from TraceLab~\cite{Zhu1} are used to model agentic serving characteristics.

\subsection{Agentic Serving Performance}
\listout{Session Recovery.}
Figure~\ref{fig:ttft} evaluates GLM-5.2 under bursty session recovery with 256K-token contexts and 512-token chunked prefill~\cite{Agrawal}. \design supports $2.1$--$4.0\times$ as more concurrent sessions than NVLink under the evaluated TTFT SLOs.
The passive all-to-all fabric reduces communication contention, while Auxiliary-Assisted Session Recovery (AASR) further improves tail latency by using auxiliary NMP nodes during recovery, spreading the transient burst across more nodes instead of concentrating it on the recovering node.

\listout{Decode TPOT.}
Figure~\ref{fig:tpot} compares TPOT for active decode sessions. After NMP accelerates the memory-intensive decode operators, MoE all-to-all becomes the main remaining bottleneck, accounting for up to 84\% of TPOT in the NVLink-based system. With direct high-bandwidth all-to-all links, \design achieves $2.9$--$7.7\times$ speedup over NMP-NVL and $1.3$--$2.3\times$ over Wafer-SiP. Although Wafer-SiP provides high link bandwidth, multi-hop all-to-all traffic creates regional congestion and reduces its effective datalink throughput.

\listout{DP Session Scheduling.}
Figure~\ref{fig:attn} evaluates DP scheduling on Qwen3 by replaying the TraceLab Codex trace~\cite{Zhu1} across decode nodes. Admission-only batching (AB) pins each session to its initially assigned node across turns to preserve KV locality~\cite{Li4}. Round-Robin (RR) ignores the previous decode location and redistributes each turn to decode nodes in cyclic order after prefill~\cite{Kwon}. Join-Shortest-Queue (JSQ) places each turn on the currently shortest decode queue, but cannot anticipate how long that turn will remain active. In contrast, P.A-RB rebalances active sessions as load evolves, reducing average attention latency by 63\%, 46\%, and 14\% over AB, RR, and JSQ, respectively. Enabled by \design's high-bandwidth all-to-all, rebalancing finishes within only 2.3\% of one TPOT.

\subsection{Optical Loss}
Table~\ref{tab:optical} summarizes the optical parameters used in our link model. We adopt 4-way wavelength (de-)interleaving. A non-interleaved 64-channel Tx--Rx path traverses up to 63 off-resonant MRRs on each side, contributing 12.6~dB loss. Four-way partitioning reduces this to 15 MRRs per side (3.0~dB total); including 2.1~dB of (de-)interleaver loss, this reduces the passive traversal loss by 7.5~dB. Accounting for the remaining Tx/Rx components, the link loss before panel routing is 13.3~dB. Adding the path-dependent SiN RDL loss increases the end-to-end loss to 13.6--19.6~dB across the panel. With a $-19.36$~dBm receiver sensitivity, the worst-case path requires $\sim$0.24~dBm/$\lambda$ from the off-panel comb source. This corresponds to $\sim$273~W optical ($\sim$1.82~kW electrical at 15\% efficiency~\cite{Wang1}) across the panel. \design's route-aware power provisioning reduces source power to $\sim$0.79~kW ($2.3\times$).

\begin{table}[t]
\centering
\caption{Optical link parameters.}
\label{tab:optical}
\vspace{-4pt}
\scriptsize
\setlength{\tabcolsep}{2pt}

\begin{tabularx}{\columnwidth}{@{}l c X c@{}}
\toprule
\textbf{Component} & \textbf{Value} & \textbf{Description} & \textbf{Source} \\
\midrule
MRR pass-through
& 0.10 dB/ring
& Off-resonant ring
& \cite{Wang1} \\

MRR modulation
& 7.3 dB
& Active Tx ring
& \cite{Wang1} \\

MRR filter
& 0.20 dB
& On-resonant Rx ring
& \cite{Wang1} \\

(De-)interleaver
& 0.35 dB/stage
& 2-way partitioning
& \cite{Wang1} \\

PIC--RDL coupling
& 0.36 dB
& SiPh--SiN transition
& \cite{Xu2} \\

SiN propagation
& 0.059 dB/cm
& Panel RDL
& \cite{Letz} \\

SiN crossing
& 0.07 dB
& Same-layer crossing
& \cite{Sacher1} \\

SiN transition
& 0.069 dB
& Inter-layer transition
& \cite{Sacher2} \\

Rx sensitivity
& $-19.36$ dBm
& 32 Gb/s/channel
& \cite{Wang1} \\

\bottomrule
\end{tabularx}
\vspace{-12pt}
\end{table}

\subsection{Area, Power, and Thermal}
For the NMP node, each M3D-DRAM die occupies 121~mm$^2$, while the logic die is sized to match four DRAM dies and provides 372.3~mm$^2$ of effective active area. Of this, 221.4~mm$^2$ (59.5\%) is used for compute, 110~mm$^2$ for DRAM PHYs and controllers, and 22.64~mm$^2$ (6.1\%) for optical-I/O electronics. Each 16-TB/s DRAM die consumes 58.9~W, while the logic die consumes 344.7~W, including 17.7~W (5.1\%) for optical-I/O drivers. The PIC adds approximately 3~W for the interleaver, modulator, and filter heaters~\cite{Wang1}.  For thermal evaluation, we model the decode node in 3D-ICE~\cite{Zhu2}, following the thermal setup used in prior work for hybrid-bonded devices~\cite{Li2,Pan}. The PIC reaches 66.03$^\circ$C, and the DRAM reaches 65.83$^\circ$C under a 300-K coolant boundary with an H200-class HTC of 40.8~kW/m$^2$K, leaving approximately 19$^\circ$C of headroom to an 85$^\circ$C limit~\cite{Pan,Li2}. With 308-K coolant, the peak temperature increases to approximately 74$^\circ$C.

\section{Conclusion}
We presented \design, a panel-scale architecture that connects compute and memory resources through direct optical links for low-latency agentic serving. It accelerates session resumption and balances work across nodes as agents pause and resume. Together, these designs deliver up to $7.7\times$ decoding speedup over an NVLink-based system and $2.3\times$ over a wafer-scale silicon-interposer system.

\section*{Acknowledgment}
This work was supported in part by PRISM, CUbiC, and CoCoSys, centers in JUMP 2.0, an SRC program sponsored by DARPA, and by NSF grants 2112665, 2211386, 2052809, 2112167, and 2550249.

\clearpage

\bibliographystyle{IEEEtran}
\bibliography{refs}
\end{document}